\documentclass{WileyMSP-template}
\usepackage{braket,mathtools}
\usepackage{amsmath,graphicx,array}
\usepackage{dcolumn,soul}%
\usepackage{amsthm}
\usepackage[figuresright]{rotating}%
\usepackage{algorithm, algorithmicx, algpseudocode}
\usepackage{listings}%
\usepackage{hyperref}
\hypersetup{pdfauthor={}}
\usepackage{textcomp}
\usepackage{gensymb}
\usepackage{xcolor}
\usepackage{graphicx}
\usepackage[square,comma,super,sort&compress]{natbib}

\usepackage{lineno}
\begin{document}
	\begin{sloppypar}
		
		\pagestyle{fancy}
		\cfoot{\thepage}
		\rhead{}

	\title{Two-Dimensional Spectroscopy of Bound States in and out of the Continuum}
	\maketitle

	
	\author{Bin-Yao Huang}
	\author{Bin-Kai Luo}
	\author{Jun-Hong An}
	\author{Qing Ai*}
	
	\dedication{}
	
	\begin{affiliations}
		Bin-Yao Huang, Bin-Kai Luo, Qing Ai\\
		School of Physics and Astronomy, Beijing Normal University, and Key Laboratory of Multiscale Spin Physics (Beijing Normal University), Ministry of Education, Beijing 100875, China\\
		Email Address: aiqing@bnu.edu.cn
		
		Jun-Hong An\\
		School of Physical Science and Technology and Lanzhou Center for Theoretical Physics, Lanzhou University, Lanzhou 730000, China\\
		Key Laboratory of Quantum Theory and Applications of MoE and Key Laboratory of Theoretical Physics of Gansu Province, Lanzhou University, Lanzhou 730000, China
	\end{affiliations}
		

		\justifying
		\begin{abstract}
			Bound states in the continuum (BICs) and out of the continuum (BOCs) are important localized modes of extended systems with applications in photonics. However, their spectroscopic identification can be difficult when localized-state features overlap with a strong continuum background. Here, two-dimensional spectroscopy (2DS) is proposed
			as a frequency-correlated spectroscopic framework for probing BICs and BOCs in a hopping-engineered one-dimensional lattice. The calculated spectra exhibit diagonal and off-diagonal features that fingerprint the localized characters of the BICs and BOCs. The peak-to-background ratio along the diagonal line of the 2DS for the modulated lattice is about one order of magnitude larger than that of a uniform lattice without bound states. Full-vector simulations map hopping rates to physical separations in a design of 51-waveguide. Unresolved in one-dimensional absorption, quasi-BIC signatures become visible in 2DS under strong loss and leakage at $Q\approx22.4$. Under position disorder, the quasi-BIC-related 2DS features remain identifiable at $Q\approx150$. Although the $Q$ distribution broadens with increasing disorder, its median remains nearly unchanged, while the mode-profile overlap remains high despite a broader distribution. These results establish 2DS as a spectroscopic approach for guiding future experimental identification and benchmarking of photonic bound states.
		\end{abstract}

		\section{Introduction}
		
		Bound states (BSs) are localized eigenmodes hosted by extended or open systems and provide a central mechanism to confine waves and tailor wave transport across photonics and condensed-matter physics \cite{plentz2005directPRL,zheng2011PRL,shi2016PRX,liang2018science,Longhi2014OL,Maggiolini2023NatMater,Bai2019PRL,mahmoodian2020PRX,scigliuzzo2022PRX,sato2024NC,CastilloMoreno2025PRL,Liu2017NatPhys}.
		Within this broad class, bound states in the continuum (BICs) represent a counterintuitive example in which the involved particle exhibits localization even though its eigenenergy lies inside a continuous band \cite{Neumann1929ZP,friedrich1985PRA,plotnik2011PRL,Wang2024PI,hsu2013Nature, Koshelev2023PU,hsu2016NRM}.
		Such an extreme confinement has enabled enhanced nonlinear optics \cite{koshelev2020Science,Cotrufo2024NatPhoton,carletti2018PRL,liu2019PRL,Kang2023NatRevPhys,Koshelev2019ACSPhot}, high-sensitivity sensing \cite{Luo2024ACSNano,liu2023NanoLetters,wang2021AFM,yesilkoy2019NP,van2024OE}, as well as optical waveguides and communication \cite{Yu2020NC,Han2024Optica,Weimann2013PRL}.
		By contrast, bound states out of the continuum (BOCs) occur in band gaps, and can arise from engineered structure or impurities \cite{JohnWang1990PRL,Corrielli2013PRL,shi2016PRX,Sanchez2017PRA,Xiao2022npjQI,Bello2019SciAdv}. Despite rapid progress in designing and observing BSs \cite{friedrich1985PRA,Marinica2008PRL,Bulgakov2008PRB,Koshelev2018PRL,Cerjan2019PRL,Bogdanov2019AP},  their spectroscopic identification in lattice and open settings is not always straightforward. Since a BIC lies inside a continuum band, its response is measured on top of a strong continuum background. Even when its state symmetry is distinct from that of the surrounding extended states, achieving an efficient symmetry-matched excitation is generally nontrivial \cite{Zhong2023Materials,Chukhrov2021PRB}. As a result, the BIC-related signal can be easily overwhelmed and effectively masked by the continuum background.
		
		Two-dimensional spectroscopy (2DS) is an advanced technique that has gained significant attention for its ability to probe the eigenenergies and dynamics of physical systems by correlating their excitation with detection frequencies \cite{Mukamel1995,Cho2009,Schlau2011CP,Ishizaki2011JPCB,Ishizaki2012ARCMP}. This technique employs phase-matched pulses with precisely-controlled time delays to generate nonlinear signals that can be Fourier transformed into two-dimensional frequency maps, revealing intricate details of excitation dynamics \cite{Jonas2003ARPC,Hybl2001JCP,Tanimura1993JCP,Brixner2004JCP,Plenio2013JCP,Fuller2015ARPC,Cho2005JPCB,Lim2019PRL,Fresch2023NRMP}. It has been widely used to analyze complex excitation features of physical systems, e.g., resolving fractional-excitation continua and echo signatures in THz coherent spectroscopy \cite{Wan2019PRL}, and revealing characteristic Fano lineshapes in discrete–continuum interference models \cite{FinkelsteinShapiro2016,Gandman2017}. The key advantages of 2DS in the phase-sensitive detection of the intermolecular interactions and the characterization of transition couplings via cross peaks \cite{Brixner2005Nature,Jana2024NL, Ito2014JCP, Nagata2007JCP,Hoshino2025JCP} have enabled its application in a wide range of systems, including many-body interactions \cite{Li2006PRL,Li2021PRX,Wan2019PRL,Kim2009ACR,Choi2020PRL}, two-dimensional materials \cite{Guo2019NatPhys,Muir2022NC,Moody2015NatCommun,Timmer2024NanoLett}, and optical devices \cite{Karki2014NC,Markmann2017OE,Lomsadze2018PRL,Timmer2023NC}. In particular, three phase-stable pulses and heterodyne detection have been used to measure a phase-matched four-wave-mixing signal in active semiconductor microcavities \cite{Wilmer2015PRB}. These capabilities make 2DS a promising tool for resolving correlation-based spectral information in low-dimensional systems. However, its use for identifying continuum-embedded localized modes in photonic systems remains largely unexplored.
		
		In this work, 2DS is proposed as a  frequency-correlated spectroscopic framework for probing BICs and BOCs in a hopping-engineered one-dimensional lattice. The lattice is driven by three phase-matched pulses, and the rephasing third-order polarization is Fourier transformed over the coherence and detection times to obtain the 2DS. The obtained 2DS exhibit diagonal peaks at the BIC/BOC energies and intermode cross peaks arising from coherences between different localized states. Compared with the uniform reference lattice, the hopping-engineered lattice shows a much larger peak-to-background contrast\cite{RatnatungaNewell1984AJ,Press2007}, while the population-time Fourier analysis independently confirms the energy spacings associated with representative cross peaks. Full-vector simulations connect the required hopping rates to practical waveguide separations in a specific design with 51 waveguides. Unresolved in one-dimensional absorption, the quasi-BIC-related features in the 2DS become identifiable, and an independent  case with strong loss further confirms their visibility at the quality factor $Q\approx22.4$. Statistics over 500 realizations for five different position disorders show that the $Q$ distribution broadens while its median remains close to 150, and that the mode-profile overlap remains high despite a broader distribution. Our results provide a theoretical basis for using 2DS in future experiments to resolve, assign, and benchmark photonic bound states in complex photonic and open quantum systems.
		
		\section{Hopping-Engineered One-Dimensional Chain}
		
		\begin{figure*}[t]
			\centering
			{\includegraphics[width=0.55\linewidth,clip]{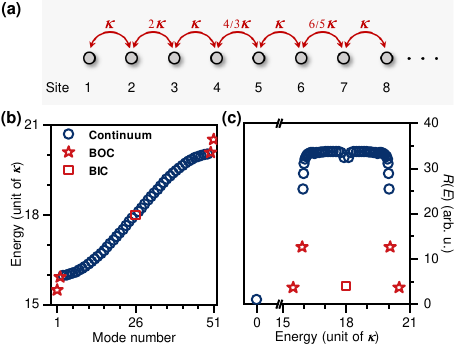}}
			\caption{(a) Schematic of a finite lattice with tailored hopping rates that supports both BICs and BOCs. (b) Numerical results for $N_s = 51$ and $\epsilon_0=18\kappa$ showing the energy spectrum. (c) Participation ratio $R(E)$ revealing a highly localized BIC at $E=18\kappa$ and four BOCs near the band edges, $E \approx 18\kappa \pm 2\kappa$.}
			\label{fig:scheme}
		\end{figure*}
		
		We consider a one-dimensional lattice with engineered hopping amplitudes, see Figure~\ref{fig:scheme}a. Its Hamiltonian reads ($\hbar=1$) \cite{Corrielli2013PRL}
		\begin{equation}\label{eq:hamiltonian}
			H = \sum_{n=1}^{N_s} (\epsilon_0-i\Gamma)|n\rangle\langle n|-\sum_{n=1}^{N_s-1 } ( \kappa_n |n\rangle\langle n+1| + \text{H.c.}),
		\end{equation}
		where $|n\rangle$ denotes the excitation localized at the site $n$, $\epsilon_0$ is the on-site energy, $\kappa_n$ is the hopping rate between the sites $n$ and $n+1$, $N_s$ is the total number of the lattice sites, and $\Gamma$ is a homogeneous background damping rate common to all lattice sites. This uniform damping term accounts for the common loss channel in the spectroscopic dynamics and gives all modes a homogeneous linewidth. The engineered hopping rates are given by
		\begin{equation}
			\label{eq:hopping}
			\kappa_n=
			\begin{cases}
				\kappa, & n\ \text{odd}, \\[1mm]
				\left(\dfrac{n}{n-1}\right)\kappa, & n\ \text{even},
			\end{cases}
			\qquad n=1,2,\ldots,N_s-1.
		\end{equation}
		The alternating coupling sequence becomes $\kappa,2\kappa,\kappa,4\kappa/3,\kappa,6\kappa/5,\ldots$. On the even bonds, the coupling enhancement relative to the uniform value is $\kappa_n-\kappa=\kappa/(n-1)$, which decreases algebraically with $n$. Thus, $\kappa_n$ progressively approaches the uniform coupling $\kappa$ away from the boundary. The system supports a single BIC and several BOCs.  \cite{Corrielli2013PRL}. In contrast, for uniform hopping with $\kappa_n=\kappa$, the system does not support localized BICs or BOCs. Figure~\ref{fig:scheme}b shows the obtained energy spectrum. The results reveal that the system possesses a band structure with a bandwidth $4\kappa$ centered at $\epsilon_0= 18\kappa$. A strongly-localized BIC at $\epsilon_0$ and four BOCs with eigenenergies $E = 15.5\kappa$, $15.9\kappa$, $20.1\kappa$, and $20.5\kappa$ are present in the energy spectrum. The participation ratio defined as $R(E) =\left( \sum_n |c_n|^4 \right)^{-1}$ \cite{molina2012PRL} for the BIC and the four BOCs are significantly smaller than those of the band states, see Figure \ref{fig:scheme}c, confirming their localized nature.
		
		\begin{figure*}[t]
			\centering
			{\includegraphics[width=1\linewidth,clip]{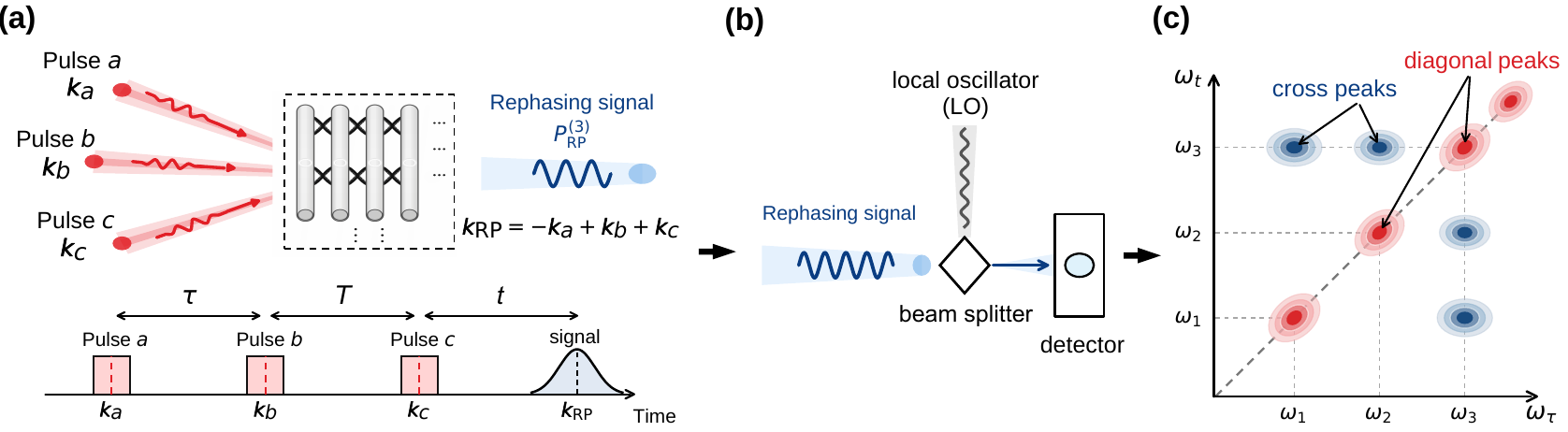}}
			\caption{Workflow of the proposed 2DS measurement.
				(a) Three pulses with wavevector $\mathbf{k}_p$ ($p=a,b,c$) sequentially illuminate the hopping-engineered one-dimensional chain, with the time delays between two sequential pulses being the coherence time $\tau$, the population time $T$, and the detection time $t$, respectively.
				(b) The rephasing signal emitted along $\mathbf{k}_{\rm RP}=-\mathbf{k}_a+\mathbf{k}_b+\mathbf{k}_c$ is mixed with a local oscillator and recorded by the heterodyne detection.
				(c) Fourier transformation of the rephasing signal with respect to $\tau$ and $t$ yields the 2DS, which correlates the excitation and  detection frequencies. Diagonal and cross peaks encode the energies of the bound states and intermode coherences, respectively.}
			\label{fig2:scheme}
		\end{figure*}
		
		\section{Two-Dimensional Spectroscopic Signatures of BICs and BOCs}
		
		\subsection{2DS excitation and detection protocol}
		
		Beyond fundamental energy information, 2DS based on pump–probe techniques resolves couplings among excited states in a multidimensional frequency domain, providing valuable insight into their dynamical relation. Figure~\ref{fig2:scheme} summarizes the essential steps of the 2DS measurement. First of all, three phase-matched pulses sequentially interact with the hopping-engineered one-dimensional chain and define the coherence time $\tau$, the population time $T$, and the detection time $t$. Then, the third-order polarization generated after the pulse sequence emits a rephasing signal along the phase-matched direction $\mathbf{k}_{\rm RP}=-\mathbf{k}_a+\mathbf{k}_b+\mathbf{k}_c$. This signal is mixed with a local oscillator and recorded via the heterodyne detection. Furthermore, for a fixed population time $T$, the detected rephasing signal is Fourier transformed with respect to $\tau$ and $t$ to obtain the 2DS, where diagonal peaks and cross peaks encode the energies of the bound states and intermode coherences, respectively.
		
		This measurement procedure has been demonstrated in active semiconductor microcavities \cite{Wilmer2015PRB}. In that experiment, three phase-stable pulses produced a third-order polarization and a phase-matched four-wave-mixing signal, whose amplitude and phase were measured with a local oscillator. The same measured quantity is used here, i.e., $P_{\rm RP}(\tau,T,t)$ radiates along $\mathbf{k}_{\rm RP}$ and is recorded by the heterodyne detection. Thus, the calculated nonlinear polarization is directly connected to an experimentally-measurable signal in the proposed photonic platform.

		To detect the BIC and BOCs, we apply three phase-matched pulses with frequencies $\omega_p$, wavevectors $\mathbf{k}_p$, Rabi frequencies $\Omega_p$, and pulse durations $\delta t_p$ ($p=a,b,c$) to the system in a controlled sequence \cite{Jonas2003ARPC,Brixner2004JCP}. Since the pulses are ultrashort in the time domain, their spectral bandwidth can be regarded as effectively covering the entire hopping-broadened band. Therefore, the near-resonance condition can be taken to hold for all driven transitions, i.e., $\omega_p \approx E_{\sigma}$. Each pulse coherently drives the transitions between the unoccupied state and the occupied states at the odd sites governed by the Hamiltonian in the interaction picture (see details in Supporting Information)
		\begin{equation}\label{eq:Vp}
			V_p= \Omega_p \left(y_{p} + y_{p}^{\dagger} \right),
		\end{equation}
		where $y_p = \sum_{m=1}^{\lfloor (N_{s}+1)/2 \rfloor}e^{-i\mathbf{k}_p\cdot\mathbf{r}_{2m-1}} |v\rangle\langle 2m-1|/(2m+1)$, $|v\rangle$ is the unoccupied state, and $\lfloor x \rfloor$ is the floor function. The system between each pairs of the pulses undergoes a free evolution governed by $H$. The corresponding evolution operator is $U(t) \equiv \exp(-iH t)$ (see details in Supporting Information). The first and second pulses are separated by a time duration $\tau$ called the coherence time. The second and third pulses are separated by a time duration $T$ called the population time. After a time duration $t$ from the third pulse, the nonlinear signal emitted in the rephasing direction $\mathbf{k}_{\rm RP} = -\mathbf{k}_a + \mathbf{k}_b + \mathbf{k}_c$ is collected, see Figure~\ref{fig2:scheme}. Starting from the initial unoccupied state $\left\vert v\right\rangle$ and completing the entire sequence, the resulting state of the system is
		\begin{equation}
			\left|\Psi(\tau,T,t)\right\rangle=U(t)U_c  U(T)U_b U(\tau) U_a \left | v  \right \rangle ,
		\end{equation}
		where $U_p \equiv  \exp(-iV_p\delta t_{p})$. The optical response is characterized by the polarization $\mathbf P(\tau,T,t)=\mathrm{Tr}[\rho(\tau,T,t)\boldsymbol{\mu}]$, where $\rho(\tau,T,t)=|\Psi(\tau,T,t)\rangle\langle\Psi(\tau,T,t)|$ and $\pmb{\mu}$ is the electric dipole operator. We assume that all transition dipoles are aligned along the one-dimensional lattice orientation $\hat{\mathbf e}_\ell$, so $\boldsymbol{\mu}=\hat{\mathbf e}_\ell\,\mu$ and we work with the polarized signal $P(\tau,T,t)\equiv \hat{\mathbf e}_\ell\!\cdot\!\mathbf P(\tau,T,t)$. By phase matching, we select the rephasing contribution with signal wavevector $\mathbf k_{\rm RP}$, and denote the corresponding third-order polarization component as $P_{\rm RP}(\tau,T,t)\equiv [P(\tau,T,t)]_{\mathbf k_s=\mathbf k_{\rm RP}}$.
		Substituting the pulse propagators $U_p$ and keeping the first order in each $\delta t_p$, we obtain
		$P_{\rm RP}(\tau,T,t)= i\,\Omega_a\Omega_b\Omega_c\,\delta t_a\delta t_b\delta t_c\,\mathrm{Tr}[\mu(\mathcal T_2+\mathcal T_3)]$ \cite{Lemmer2015PRL,Zhang2025JCTC} (see details in Supporting Information), where
		\begin{eqnarray}
			\mathcal{T}_2 &=& U(t)U(T) y_b^\dagger U(\tau)  |v\rangle\langle v| y_a U^\dagger(\tau) U^\dagger(T)y_c^\dagger U^\dagger(t),  \\
			\mathcal{T}_3 &=& U(t)y_c^\dagger U(T) U(\tau)|v\rangle\langle v| y_a  U^\dagger(\tau) y_b^\dagger U^\dagger(T) U^\dagger(t).
		\end{eqnarray}
		Here $\mathcal{T}_2$ and $\mathcal{T}_3$ denote the contributions to the rephasing third-order polarization by the stimulated emission and the ground state bleach \cite{Mukamel1995}, respectively.
		
		For each fixed population time $T$, the 2DS is obtained by Fourier
		transforming the time-domain rephasing polarization with respect to
		the coherence time $\tau$ and detection time $t$,
		\begin{equation}
			\widetilde{P}_{\rm RP}(\omega_{\tau},T,\omega_t)
			\equiv
			\mathcal{F}_{\tau,t}
			\left[
			P_{\rm RP}(\tau,T,t)
			\right],
		\end{equation}
		where $\omega_\tau$ and $\omega_t$ are the excitation and detection
		frequencies, respectively. Experimentally,
		$P_{\rm RP}(\tau,T,t)$ radiates a phase-matched third-order signal
		field $E_{\rm RP}^{(3)}(\tau,T,t)$, which can be mixed with a
		phase-stable local oscillator and measured by heterodyne detection.
		
		Unlike localization spectrum described in Figure~\ref{fig:scheme}c, which merely presents the static positions of the bound states beneath
		the continuum background, 2DS reveals their coupling dynamics with respect to the excitation and
		detection frequencies. As shown in Figure \ref{fig2:scheme}c, the diagonal peaks in a typical 2DS mark resonant spectral features for which the
		excitation and detection frequencies coincide, whereas the cross
		peaks correlate distinct spectral features and, together with their
		population-time dependence, reveal intermode coherences and dynamics
		that are not directly resolved in a one-dimensional spectrum. 
		
		\subsection{2DS fingerprints of BICs and BOCs}
\begin{figure*}[t]
			\centering
			{\includegraphics[width=0.65\linewidth,clip]{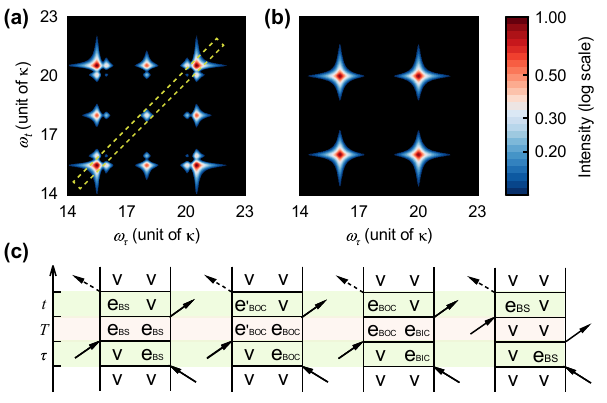}}
			\caption{(a) 2DS in the presence of BSs for $T = 0$ and $\Gamma = 0.1 \kappa$ with $N_s=51$. The yellow dashed block surrounds the five diagonal peaks satisfying $\omega_t=\omega_\tau$. (b) 2DS in the absence of BSs $T = 0$ and $\Gamma = 0.1 \kappa$ with $N_s=51$. The color bar is plotted on a logarithmic scale to enhance visibility. (c) Double-sided Feynman diagrams for the 2DS signal in (a). Evolution during $T$ is marked in pink, and evolutions during $\tau$ and $t$ are highlighted in green. In (c), $v$ denotes the initial unoccupied state; $e_{\rm BIC}$ and $e_{\rm BOC}$ denote the localized BIC and BOC eigenmodes, respectively; and $e_{\rm BS}$ denotes either a BIC or a BOC eigenmode.}
			\label{fig3:scheme}
		\end{figure*}

		We perform numerical simulations of the 2DS response of the hopping-engineered one-dimensional chain with the nearest-neighbor coupling profile defined by Equation~(\ref{eq:hopping}). We take a time step of $\Delta t = 0.02\kappa^{-1}$ and maximal excitation and detection times as $\tau_{\text{max}} = t_{\text{max}} = 20\kappa^{-1}$. All of the pulses have common Rabi frequency $\Omega_p = 20\kappa$ and duration $\delta t_p = 5\times 10^{-4}\kappa^{-1}$, with the square-pulse approximation employed for numerical stability. Keeping $T$ fixed and performing a 2D Fourier transform on the obtained time-domain rephasing signal $P_{\text{RP}}(\tau, T, t)$ with respect to $\tau$ and $t$, we arrive at the frequency-domain 2DS as $\tilde{P}_{\mathrm{RP}}(\omega_{\tau},T,\omega_{t})$. Here, $\omega_\tau$ and $\omega_t$ are the excitation and detection frequencies, respectively. The obtained numerical result in Figure~\ref{fig3:scheme}a clearly reveals 25 distinct peaks. They can be classified into two categories, i.e., five diagonal peaks satisfying $\omega_t=\omega_\tau$ and 20 cross peaks with $\omega_t\neq\omega_\tau$. The positions of these peaks directly correspond to the eigenenergies identified in the band structure of Figure~\ref{fig:scheme}b. Specifically, the diagonal peak located at (18$\kappa$, 18$\kappa$) corresponds to the BIC observed at $E = 18\kappa$ in the energy spectrum, while the other four diagonal peaks at $\omega_\tau=\omega_t=15.5\kappa,15.9\kappa,20.1\kappa,20.5\kappa$ originate from the BOCs near the band edges. The 20 cross peaks are assigned to the pathways involving inter-mode coherences, i.e., off-diagonal density-matrix elements $|e_i\rangle\langle e_j|$ $(i\neq j)$ with $e_{i/j}$ being the one BIC and four BOCs obtained by diagonalizing $H$. For comparison, Figure~\ref{fig3:scheme}b presents the 2DS under uniform-hopping conditions with $\kappa_n = \kappa$, where all other parameters remain identical. In this case, the system supports neither BICs nor BOCs due to the absence of engineered hopping modulation. However, the van Hove singularities at the band edges enhance the density of states \cite{vanHove1953PR}, giving rise to two diagonal peaks at $\omega_t=\omega_\tau=16\kappa$ and $20\kappa$ that are exactly at band edges. The comparison between the results of the modulated and uniform hopping rates confirms that the 2DS supplies a direct detection of the eigenenergies of the BOCs and BICs.
		
		To interpret the peak pattern in Figure~\ref{fig3:scheme}a, we use the double-sided Feynman diagrams, which compactly encode the density-matrix pathway of the third-order rephasing signal selected by $\mathbf{k}_{\rm RP}$ \cite{Mukamel1995,Jonas2003ARPC}. The two vertical lines represent the ket and bra branches of $\rho$, with time running upward. Each arrow denotes a light--matter interaction on one line. From the bottom to the top, the three interactions correspond to pulses $a$, $b$, and $c$ with wave vectors $\mathbf{k}_a$, $\mathbf{k}_b$, and $\mathbf{k}_c$, respectively. An arrow pointing toward the line creates an excitation, whereas an arrow pointing away induces a de-excitation. The connection between the diagrams and the peak positions of 2DS follows directly from the two free evolutions during the $\tau$ and $t$ intervals. If the pathway evolves from $|e_i\rangle\langle e_j|$ during the $\tau$ interval, the system acquires a phase factor with $\Delta E_\tau=E_i-E_j$.
		If it evolves from $|e_{i'}\rangle\langle e_{j'}|$ during the $t$ interval, it acquires a phase factor with $\Delta E_t=E_{i'}-E_{j'}$ instead.
		After double Fourier transforming the rephasing signal with respect to $\tau$ and $t$, respectively, the pathway contributes a peak centered at $(\omega_\tau,\omega_t)\approx(\Delta E_\tau,\Delta E_t)$. Equal energy differences in both intervals yield the diagonal peaks, i.e., $\omega_\tau=\omega_t$, whereas unequal energy differences yield the cross peaks. Here we choose the unoccupied state as the energy reference and set $E_v=0$. In Figure~\ref{fig3:scheme}(c), the first three diagrams correspond to the contribution $\mathcal{T}_2$ from the stimulated emission, while the last diagram corresponds to the contribution $\mathcal{T}_3$ from the  ground-state bleach.
		
		For the first diagram, in the $\tau$ interval the system evolves from $|v\rangle\langle e_{\rm BS}|$ and in the $t$ interval it evolves from $|e_{\rm BS}\rangle\langle v|$. Thus, $\Delta E_\tau=\Delta E_t=E_{\rm BS}$ and this pathway contributes to the diagonal peak at $(\omega_\tau,\omega_t)=(E_{\rm BS},E_{\rm BS})$. For the last diagram, the density matrix stays in $|v\rangle\langle v|$ during the $T$ interval. The same energy differences are observed in both the $\tau$ and $t$ intervals as in the first diagram, and thus it contributes to the same diagonal peak. The second and third diagrams involve different localized modes in the two intervals and therefore generate the cross peaks. In the second diagram, since in the $\tau$ interval the system evolves from $|v\rangle\langle e_{{\rm BOC}}|$ while in the $t$ interval it evolves from $|e'_{{\rm BOC}}\rangle\langle v|$, these produce a BOC--BOC$'$ cross peak at $(\omega_\tau,\omega_t)=(E_{{\rm BOC}},\,E'_{{\rm BOC}})$. In the third diagram, during the $\tau$ interval it evolves from $|v\rangle\langle e_{\rm BIC}|$ while in the $t$ interval it evolves from $|e_{{\rm BOC}}\rangle\langle v|$, these yield the BIC--BOC cross peak at $(\omega_\tau,\omega_t)=(E_{\rm BIC},\,E_{{\rm BOC}})$.
		
\begin{figure*}[ht]
			\centering
			{\includegraphics[width=0.5\linewidth,clip]{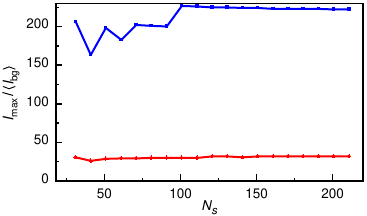}}
			\caption{Dependence of the maximum peak-to-background ratio $I_{\max}/\langle I_{\rm bg}\rangle$ on system size $N_s$ in the 2DS for $T=0$.  Modulated-hopping case with BIC and BOCs, represented by blue dots and solid line.  Uniform-hopping case with neither BIC nor BOCs, represented by red dots and solid line.}
			\label{fig4:scheme}
		\end{figure*}

		Figure~\ref{fig4:scheme} quantifies the dependence of the peak-to-background ratio along the diagonal line $\omega_t=\omega_\tau$ of the 2DS $I_{\max}/\langle I_{\rm bg}\rangle$ on the system size $N_s$ extracted from the 2DS, where $I_{\max}=\max I(\omega)$ is the peak intensity along the diagonal line and $\langle I_{\rm bg}\rangle$ is the baseline level of the 2DS along the same diagonal line estimated by an iterative one-sided outlier-rejection procedure that clips only high-intensity outliers \cite{RatnatungaNewell1984AJ,Press2007}.
		Therefore, the peak-to-background ratio $I_{\max}/\langle I_{\rm bg}\rangle$ directly measures how prominently the strongest diagonal peak emerges above the continuum background.
		For the modulated-hopping lattice, the extracted peak-to-background ratio stays about $250$ for the explored sizes. It is consistent with Figure~\ref{fig3:scheme}a for $N_s=51$, where the BIC/BOC-related diagonal peaks dominate the 2DS. As $N_s$ increases, the ratio manifests a reduced fluctuation followed by a rise around $N_s=101$, indicating an enhancement of the visibility of the diagonal peaks.
		In contrast, for the uniform-hopping case without the BIC nor BOC, the peak-to-background ratio has been approximately around 25.
		This trend is consistent with Figure~\ref{fig3:scheme}b, where only significantly-weaker diagonal features remain. It is attributed to the van Hove singularities at the band edges that enhance the spectral density, rather than by the localized BSs.
		Therefore, Figure~\ref{fig4:scheme} establishes a distinction between the modulated and uniform lattices. The persistently-larger peak-to-background ratio in the modulated case provides a size-robust spectroscopic signature of the BSs, whereas the uniform lattice shows only modest contrast arising from continuum band-edge effects.
		
\begin{figure*}[t]
			\centering
			{\includegraphics[width=0.6\linewidth,clip]{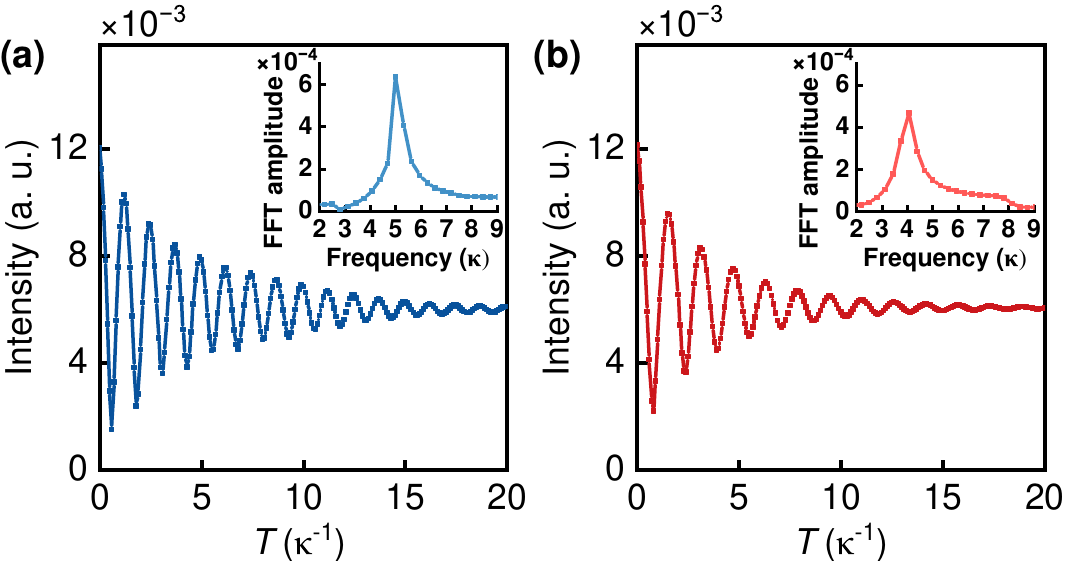}}
			\caption{Population-time traces of representative off-diagonal features and their Fourier spectra. (a) Intensity of the off-diagonal peak at $(\omega_\tau,\omega_t)=(15.5\kappa,20.5\kappa)$ for the modulated-hopping lattice, corresponding to Figure~\ref{fig3:scheme}a. (b) Intensity of the off-diagonal feature at $(\omega_\tau,\omega_t)=(16\kappa,20\kappa)$ for the uniform-hopping lattice, corresponding to Figure~\ref{fig3:scheme}b. Insets show the Fourier-transformed amplitudes with respect to $T$, with dominant peaks near (a) $5\kappa$ and (b) $4\kappa$, consistent with the corresponding energy differences.}
			\label{fig5:scheme}
		\end{figure*}

		To better interpret the 2DS patterns in Figure~\ref{fig3:scheme}, we further analyze the population-time dynamics of representative off-diagonal features and perform a Fourier transform with respect to $T$, as shown in Figure~\ref{fig5:scheme}. For the modulated-hopping lattice, we track the off-diagonal peak at $(\omega_\tau,\omega_t)=(15.5\kappa,20.5\kappa)$ in Figure~\ref{fig3:scheme}a. The signal exhibits a clear oscillation as $T$ increases. The Fourier spectrum of this trace shows a dominant peak near $5\kappa$, which agrees with the energy difference between the two involved localized modes, i.e., $20.5\kappa-15.5\kappa=5\kappa$. This correspondence provides a frequency-domain confirmation of the off-diagonal peak position in the 2DS. For the uniform-hopping lattice, we analyze the off-diagonal feature at $(\omega_\tau,\omega_t)=(16\kappa,20\kappa)$ in Figure~\ref{fig3:scheme}b. This feature also exhibits an oscillatory $T$ dependence. The Fourier spectrum shows a dominant component near $4\kappa$, consistent with the energy separation between the two band-edge frequencies, i.e., $20\kappa-16\kappa=4\kappa$. Combined with the analysis in Figure~\ref{fig4:scheme}, the above results provide complementary evidence from two aspects of the 2DS features, namely the intensities and locations of the peaks, and therefore more comprehensively support the interpretation of the differences between the 2DS of the modulated and uniform lattices in Figure~\ref{fig3:scheme}.
		
		\section{Physical Implementation and Imperfections in Practical Realization}
		\label{sec:physical_implementation}
		
		\subsection{Waveguide-array implementation and mapping}
		
		\begin{figure*}[t]
			\centering
			\includegraphics[width=0.8\linewidth,clip]{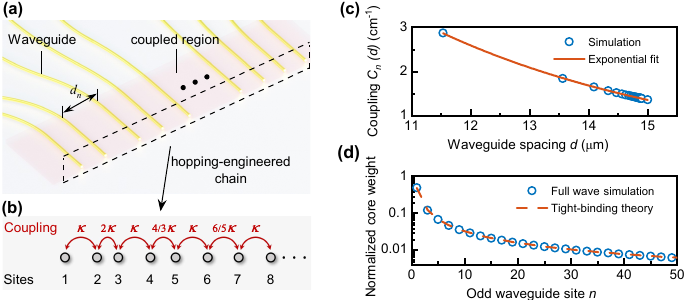}
			\caption{
				Coupled-waveguide implementation and full-wave validation of the effective hopping model. (a) A coupled optical-waveguide array, where the separations $d_n$ control the nearest-neighbor couplings. (b) The corresponding hopping-engineered chain. (c) Waveguide coupling $C_n(d)$ versus separation $d$, calculated from the even--odd supermode splitting. The solid line shows the exponential fit. (d) Normalized core weight of the localized qBIC mode in the 51-waveguide array, obtained from the full-wave simulation and the tight-binding model.}
			\label{fig6:scheme}
		\end{figure*}
		
		The hopping-engineered one-dimensional chain considered above can be implemented in coupled optical-waveguide arrays, as schematically shown in Figure~\ref{fig6:scheme}. Figure~\ref{fig6:scheme}a shows a coupled optical-waveguide array, where the separation $d_n$ between two adjacent waveguides tunes their coupling strength. In Figure~\ref{fig6:scheme}b, the same structure is mapped to an effective hopping-engineered chain. In such a platform, each waveguide corresponds to one lattice site, and the coupling between neighboring waveguides provides the nearest-neighbor hopping amplitude. Under the coupled-mode approximation, the field amplitude $a_n(z)$ in the $n$-th waveguide obeys \cite{Lederer2008PhysRep,Yan2024npjNano}
		\begin{equation}
			\label{eq:waveguide_mapping}
			i\frac{\partial a_n(z)}{\partial z}
			=
			\left(\beta_n-i\alpha_n\right)a_n(z)
			-
			C_{n-1}a_{n-1}(z)
			-
			C_na_{n+1}(z),
		\end{equation}
		where $\beta_n$ and $\alpha_n$ are the propagation constant and propagation loss of the $n$-th waveguide, respectively, and $C_n$ is the coupling between waveguides $n$ and $n+1$. The boundary conditions are $C_0=C_{N_s}=0$. Such a coupled-waveguide array can be well analyzed by the discrete tight-binding treatment\cite{plotnik2011PRL,Garanovich2012PhysRep}. To make the mapping explicit, we introduce the state vector of the waveguide array as
		\begin{equation}
			|\psi(z)\rangle=\sum_{n=1}^{N_s}a_n(z)|n\rangle,
		\end{equation}
		where $|n\rangle$ denotes the excitation localized at the $n$-th waveguide, and $a_n(z)=\langle n|\psi(z)\rangle$ is the corresponding modal amplitude. Equation~(\ref{eq:waveguide_mapping}) can then be written in the Schr\"odinger-like form
		\begin{equation}
			i\frac{\partial}{\partial z}|\psi(z)\rangle
			=
			H_{\rm wg}|\psi(z)\rangle,
		\end{equation}
		with
		\begin{equation}
			H_{\rm wg}
			=
			\sum_{n=1}^{N_s}
			(\beta_n-i\alpha_n)|n\rangle\langle n|
			-
			\sum_{n=1}^{N_s-1}
			\left(
			C_n|n\rangle\langle n+1|
			+\mathrm{H.c.}
			\right).
		\end{equation}
		
		Thus, the waveguide field amplitudes $a_n(z)$ play the role of the wavefunction coefficients of the effective tight-binding chain. With the correspondence $\beta_n\leftrightarrow\epsilon_n$, $\alpha_n\leftrightarrow\Gamma_n$, and $C_n\leftrightarrow\kappa_n$, the coupled-waveguide equation maps onto the effective one-dimensional hopping Hamiltonian introduced above. For the engineered chain used in the above calculation, $\beta_n=\beta_0$ and $\alpha_n=\Gamma$, while the engineered-hopping profile is implemented through the position-dependent couplings $C_n=\kappa_n$.

		To connect the hopping coefficients to a specific geometry, we perform full-vector finite-element mode calculations for femtosecond-laser-written fused-silica waveguides at $633~{\rm nm}$. The cladding index is $1.45702$, and the circular core radius is $2.0~\mu{\rm m}$, and the core-index increase is $\Delta n=1.15\times10^{-3}$. For two identical waveguides, the coupling is obtained from the even and odd supermode propagation constants as
		\begin{equation}
			C_n(d)=\frac{|\beta_{\rm even}(d)-\beta_{\rm odd}(d)|}{2}.
		\end{equation}
		Over the required separation range $d=11.534$--$15.000~\mu{\rm m}$, the simulation results are fitted by
		\begin{equation}
			C_n(d)=1.35847\exp[-0.215128(d-15)]~{\rm cm}^{-1},
		\end{equation}
		where $d$ is in units of $\mu{\rm m}$. The relative root-mean-square deviation of the fit is $0.145\%$.
		
		Using this relation, we determine the 50 separations of the complete 51-waveguide array and solve its full cross section. The weight on each waveguide is obtained by integrating $|E|^2$ over its core and normalizing over all 51 cores. Figure~\ref{fig6:scheme}d compares the resulting localized site-weight profile with the tight-binding result $w_n^{\rm TB}=|c_n|^2/\sum_m|c_m|^2$. Their squared overlap is $99.773\%$. The full-wave core participation ratio is $3.8838$, compared with $3.9574$ from the nearest-neighbor tight-binding model. Therefore, each coupling coefficient used in the model corresponds to a specific waveguide separation.

		A closely-related hopping-engineered waveguide-array platform has already been experimentally demonstrated~\cite{Corrielli2013PRL}. In addition, effective one-dimensional nearest-neighbor coupled-cavity chains can also be constructed in photonic-crystal CROW platforms, where line-defect nanocavities act as lattice sites and the intercavity coupling can be tuned geometrically~\cite{Takesue2013NC}. Thus, both coupled-waveguide arrays and photonic-crystal coupled-cavity structures provide relevant routes toward physical realization.
		
		\subsection{Finite-linewidth quasi-BIC}
		
		\begin{figure*}[t]
			\centering
			\includegraphics[width=0.7\linewidth,clip]{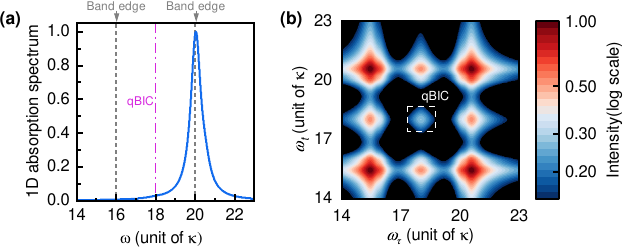}
			\caption{
				Finite-linewidth quasi-BIC under loss and leakage.
				(a) Conventional one-dimensional absorption spectrum, (b) 2DS for $T=0$. The parameters for the simulation are $\Gamma=0.25\kappa$, $\gamma_{\rm leak}=0.30\kappa$, $\gamma_{r0}=0.10\kappa$, and $W_\gamma=0.80$ with $N_s=51$.}
			\label{fig7:scheme}
		\end{figure*}
		
		In practical realizations, BICs can acquire finite linewidths because of material absorption, leakage, surface roughness, and structural disorder. Such finite-lifetime resonances are commonly referred to as quasi-BICs~\cite{hsu2016NRM,Sadrieva2017ACSPhotonics}. Motivated by these realistic nonideal channels, we introduce homogeneous propagation loss, waveguide-dependent excess loss, and boundary leakage to the effective non-Hermitian Hamiltonian as
		\begin{equation}
			H_{\rm eff}
			=
			\sum_{n=1}^{N_s} (\epsilon_0-i\Gamma)|n\rangle\langle n|
			-\sum_{n=1}^{N_s-1}
			\left(
			\kappa_n |n\rangle\langle n+1|
			+\mathrm{H.c.}
			\right)
			-\frac{i}{2}\sum_{n=1}^{N_s}\gamma_n |n\rangle\langle n|.
		\end{equation}
		Here, $\Gamma$ describes uniform background loss common to all waveguides, such as material absorption or propagation loss. The term $\gamma_n$ represents waveguide-dependent excess loss in the effective lattice description, which can arise from fabrication imperfections, local scattering, or spatially nonuniform leakage. We model it as
		\begin{equation}
			\gamma_n=\gamma_{r0}(1+W_\gamma r_n),
		\end{equation}
		where $r_n$ is uniformly distributed in $[-1,1]$. To mimic additional leakage from the boundary waveguide to external modes, we further replace $\gamma_1\rightarrow\gamma_1+\gamma_{\rm leak}$. In Figure~\ref{fig7:scheme}, we use $\Gamma=0.25\kappa$, $\gamma_{\rm leak}=0.30\kappa$, $\gamma_{r0}=0.10\kappa$, and $W_\gamma=0.80$. Under these nonideal conditions, the ideal BIC near $18\kappa$ is converted into a quasi-BIC with finite linewidth. The extracted linewidth is $\Delta_{\rm qBIC}\simeq0.802\kappa$, which is about 20\% of the continuum bandwidth $\Delta_{\rm band}=4\kappa$. The corresponding quality factor is $Q_{\rm qBIC}\simeq22.4$. Therefore, the quasi-BIC is no longer a sharp isolated mode, making its identification from a one-dimensional spectrum difficult.
		
		To compare the 2DS with a conventional one-dimensional absorption spectrum, we calculate the linear absorption lineshape using the standard linear-response dipole-correlation formalism~\cite{Mukamel1995} as
		\begin{equation}
			I_{\rm abs}(\omega)\propto
			{\rm Re}\int_0^\infty dt\, e^{i\omega t}C_{\mu\mu}(t),
		\end{equation}
		where for the present single-excitation model
		\begin{equation}
			C_{\mu\mu}(t)=
			\langle\phi_\mu|e^{-iH_{\rm eff}t}|\phi_\mu\rangle .
		\end{equation}
		Here $|\phi_\mu\rangle$ denotes the optically-excited bright state. As shown in Figure~\ref{fig7:scheme}a, the quasi-BIC feature around $18\kappa$ can not be effectively resolved in the one-dimensional absorption spectrum because of the finite linewidth and the strong band-edge background. In contrast, the quasi-BIC can still be identified by its diagonal feature and associated cross-peak pattern in the corresponding 2DS, as shown in Figure~\ref{fig7:scheme}b.
		
		\subsection{Position-disordered quasi-BIC}

		To examine whether the 2DS signatures remain observable for quasi-BIC with $Q$ of the order 100, we introduce position disorder using the full-wave coupling relation in Figure~\ref{fig6:scheme}c. The separation of each bond is changed according to
		\begin{equation}
			d_n\rightarrow d_n+\delta d_n,
		\end{equation}
		where $\delta d_n$ is independently and uniformly distributed in $[-\delta d_{\max},\delta d_{\max}]$. The corresponding coupling becomes
		\begin{equation}
			C_n\rightarrow C_n\exp(-\eta_d\delta d_n),
		\end{equation}
		where $\eta_d=0.215128~\mu{\rm m}^{-1}$ is obtained from the numerical fit and $\delta d_{\max}=W_\kappa/\eta_d$. This model modifies the coupling coefficients but does not introduce an extra loss channel.
		
		We include the uniform loss, the boundary leakage, and the site-dependent excess loss with respectively $\Gamma=0.0535\kappa$, $\gamma_{\rm leak}=0.02\kappa$, $\gamma_{r0}=0.003\kappa$, and $W_\gamma=0.50$. These loss terms are effective parameters of the model. This $\Gamma$ corresponds to a realistic spectral quality factor around 150.
		
		For each $W_\kappa=0$, $0.025$, $0.050$, $0.075$, and $0.100$, we generate 500 independent realizations, giving 2500 eigenmode calculations in total. Let $\mathbf{c}^{(0)}$ denote the normalized qBIC mode without the position disorder. For each random array, the qBIC-related mode is identified by the largest squared normalized overlap
		\begin{equation}
			\mathcal{O}_\mu=\left|\mathbf{c}_\mu^\dagger\mathbf{c}^{(0)}\right|^2.
		\end{equation}
		As an independent check, we also identify the mode whose energy is closest to the reference qBIC energy. From its complex eigenenergy, the linewidth and quality factor are
		\begin{equation}
			\Delta_{\rm qBIC}=-2{\rm Im}(E_{\rm qBIC}),\qquad
			Q_{\rm qBIC}=\frac{{\rm Re}(E_{\rm qBIC})}{\Delta_{\rm qBIC}}.
		\end{equation}
		
\begin{figure*}[t]
			\centering
			\includegraphics[width=0.6\linewidth,clip]{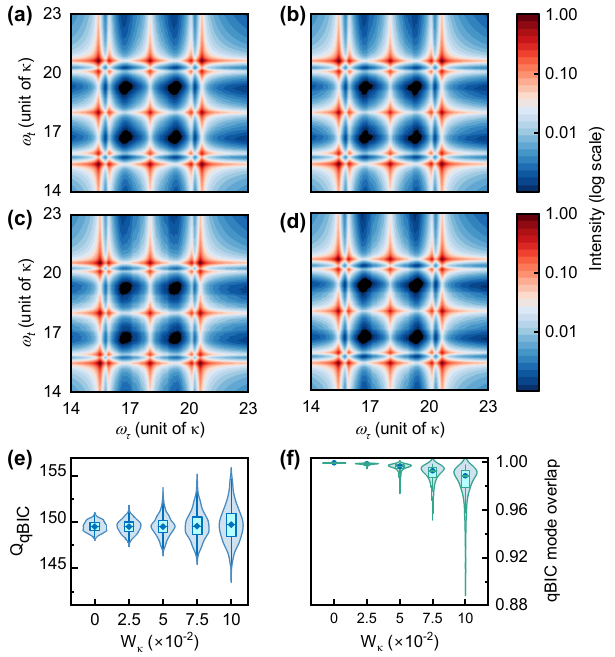}
			\caption{
				The effects of the position disorder on the quasi-BIC at $Q$ of the order 100. (a)--(d) Representative 2DS at $W_\kappa=0.025$, $0.050$, $0.075$, and $0.100$, selected by the $Q_{\rm qBIC}$ closest to the median of each group. Their quality factors are 149.53, 149.54, 149.60, and 149.74, respectively. (e) Distribution of $Q_{\rm qBIC}$ and (f) distribution of the squared mode-profile overlap $\mathcal{O}_\mu$. Each violin contains 500 independent realizations. The box spans the 25th--75th percentiles. The center line is the median. The whiskers mark the 2.5th and 97.5th percentiles, and the diamond marks the mean. The parameters are $T=0$, $N_s=51$, $\Gamma=0.0535\kappa$, $\gamma_{\rm leak}=0.02\kappa$, $\gamma_{r0}=0.003\kappa$, and $W_\gamma=0.50$.}
			\label{fig8:scheme}
		\end{figure*}

		For Figures~\ref{fig8:scheme}a--\ref{fig8:scheme}d, we select the realization whose $Q_{\rm qBIC}$ is closest to the median of each nonzero-disorder group. The four panels correspond to $W_\kappa=0.025$, $0.050$, $0.075$, and $0.100$, with $Q_{\rm qBIC}=149.53$, $149.54$, $149.60$, and $149.74$, respectively. These representative spectra show that the qBIC-related diagonal and cross peaks remain identifiable for $Q$ of the order 100.
		
		Figure~\ref{fig8:scheme}e shows the distribution of $Q_{\rm qBIC}$ for the 500 realizations at each disorder strength. The median remains between 149.52 and 149.74, while the distribution becomes broader as $W_\kappa$ increases. The position disorder changes the couplings without introducing additional loss, so it does not cause a clear decrease of the median $Q$. The broader distribution results from the redistribution of the mode over sites with different excess losses.
		
		Figure~\ref{fig8:scheme}f shows the distribution of the squared mode-profile overlap $\mathcal{O}_\mu$. Its median decreases from $0.99950$ at $W_\kappa=0$ to $0.98867$ at $W_\kappa=0.100$, and the distribution also becomes broader. Thus, the typical qBIC mode remains close to the reference mode, while the variation of its spatial profile increases with the position disorder.

		\section{Conclusion}
		In summary, we have proposed 2DS as a frequency-correlated spectroscopic framework for probing BICs and BOCs in a hopping-engineered one-dimensional lattice. In the ideal designed lattice, the 2DS displays pronounced diagonal peaks associated with the BIC and BOCs, as well as cross peaks arising from coherences between different localized modes. The double-sided Feynman diagrams clarify the rephasing pathways responsible for these diagonal and cross-peak structures. Compared with a uniformly-coupled reference lattice, the hopping-engineered lattice shows an approximately one-order-of-magnitude enhancement of the peak-to-background ratio along the diagonal line of 2DS, demonstrating stronger bound-state visibility. The population-time analysis of representative off-diagonal features further confirms the corresponding energy spacings through Fourier spectra.
		
		We have also connected the effective hopping model to experimentally-relevant photonic platforms, including coupled waveguide arrays and photonic-crystal coupled-resonator chains. Full-vector simulations relate the required hopping rates to physical separations in a specific 51-waveguide design. Under nonuniform loss and boundary leakage, the ideal BIC is converted into a finite-linewidth quasi-BIC that is difficult to resolve in a one-dimensional absorption spectrum, whereas its diagonal and cross-peak signatures remain visible in 2DS. For five position-disorder strengths, statistics over 500 realizations at each strength show that the distribution of $Q$ broadens while its median remains close to 150, and that the mode-profile overlap remains high despite a broader distribution. The quasi-BIC-related 2DS features remain identifiable, and these features also remain visible in an independent strong-loss case with $Q\approx22.4$. These results establish 2DS as a spectroscopic framework that provides theoretical guidance for future experimental identification and benchmarking of localized photonic bound-state signatures under both ideal and nonideal conditions.
		
		\vspace{1cm}

	    \raggedright
		\medskip
		\textbf{Acknowledgements} \par 
		\justifying
		
      \noindent 
		The work is supported by the National Natural Science Foundation of China (Grants No.~62461160263, No.~124B2090, No.~12275109, No.~92576202, and No.~12247101), and Quantum Science and Technology-National Science and Technology Major Project (Grants No. 2023ZD0300200 and No. 2023ZD0300904), and Guangdong Provincial Quantum Science Strategic Initiative under Grant No.~GDZX2505004, the Fundamental Research Funds for the Central Universities (Grant No.~lzujbky2025-jdzx07), and the Natural Science Foundation of Gansu Province (Grants No.~22JR5RA389 and No.~25JRRA799).
		\end{sloppypar}

		\raggedright
		\medskip
		\textbf{Supporting Information} \par 
		Supporting Information is provided as a separate file.
		\vspace{1cm}

	\medskip
	
	\raggedright
	\textbf{Conflict of Interest}\\
	\noindent\justifying The authors declare no conflict of interest.
	\vspace{1cm}
	
	\raggedright
	\textbf{Data Availability Statement}\\
	\noindent\justifying The data that support the findings of this study are available on request from the corresponding author.
	
	\raggedright
	\justifying
	\bibliographystyle{FOP}
	\bibliography{ref}

	\clearpage

\end{document}